\documentclass[journal,s10pt]{IEEEtran}
\usepackage{amsfonts,amssymb}
\usepackage{amsmath}
\usepackage{array}
\usepackage{cite}
\usepackage{url}
\usepackage{xcolor}
\usepackage{cite,graphicx,amsmath,amssymb}
\usepackage{subfigure}
\usepackage{fancyhdr}
\usepackage{mdwmath}
\usepackage{mdwtab}
\usepackage{amsthm}
\usepackage{booktabs}
\usepackage{multirow}
\usepackage{longtable}
\usepackage{rotating}
\usepackage{makecell}
\usepackage[hidelinks]{hyperref}
\usepackage{algorithm}
\usepackage{algpseudocode}

\newtheorem{remark}{Remark}
\newtheorem{theorem}{Theorem}

\newtheorem{lemma}{Lemma}

\newtheorem{corollary}{Corollary}

\newtheorem{proposition}{Proposition}

\begin{document}

\title{Curved Beam Based Codebook Design for Near-Field Communications}

\author{Authors}
\author{Ziyi~Xie,~\IEEEmembership{Member,~IEEE,}~Yiwei~Wang, Changyang She,~\IEEEmembership{Senior Member,~IEEE}

\thanks{Ziyi Xie and Changyang She are with the School of Information Science and Technology, Harbin Institute of Technology, Shenzhen 518055, China, and the Guangdong Provincial Key Laboratory of Aerospace Communication and Networking Technology, Shenzhen 518055, China (email: xieziyi@hit.edu.cn; shechangyang@hit.edu.cn).}
\thanks{Yiwei Wang is with the School of Information Science and Technology, Harbin Institute of Technology, Shenzhen 518055, China (e-mail: 25S152032@stu.hit.edu.cn).}
}





\maketitle

\begin{abstract}
A novel curved beam based codebook is proposed for near-field communications, where the continuous curved beam trajectory is exploited to improve spatial coverage under the limited codebook size constraint. Based on the caustic principle, a parameterized framework for rotated curved beams is developed, characterizing the beam trajectory by trajectory shape parameters and a rotation angle. The exact phase profile required for generating rotated curved beams is derived, and a closed-form approximation is further obtained under the paraxial condition. For the codebook construction, the spatial correlation of curved beam vectors is analytically evaluated to guide the parameter sampling strategies. Based on the constructed codebook, a maximum received power problem is formulated for optimal codeword selection. To reduce the beam training overhead, three efficient beam search schemes are developed, including hierarchical search, location-aided search, and vision-aided search. The simulation results reveal that: 1) the proposed curved beam codebook achieves more stable near-field coverage than conventional focused and steering beam codebooks under limited codebook sizes; 2) the beam training overhead is significantly reduced by employing the vision-aided and location-aided schemes, thereby improving the effective data rate.
\end{abstract}

\begin{IEEEkeywords}
Beam search scheme, codebook design, curved beams, near-field communications
\end{IEEEkeywords}

\section{Introduction}
Driven by the demand for Tbps data rates and emerging real-time intelligent services, future sixth-generation (6G) networks are inevitably migrating toward the millimeter-wave (mmWave) and terahertz (THz) spectrum\cite{6Gsurvey}. Although high-frequency communications provide higher capacity by exploiting abundant bandwidth, severe propagation attenuation and blockage sensitivity at these frequency bands pose challenges to link reliability and coverage. To compensate for the increased propagation loss, large-scale antenna arrays are widely employed to provide high array gain and enhance spatial energy concentration\cite{LMIMO2024}. With higher carrier frequencies and electrically large array apertures, the near-field region is significantly extended, and the conventional far-field plane-wave assumption becomes insufficient\cite{NFLiusurv,NFDoF}. In the near-field regime, electromagnetic propagation is governed by spherical wavefronts, enabling beamforming to achieve both angular-domain steering and distance-domain energy focusing. However, the enhanced focusing capability also leads to a reduced effective beam coverage, resulting in higher near-field beam-search and training overhead.

The spherical wave characteristic in the near field provides additional spatial degrees of freedom for wavefront manipulation. While existing literature has primarily investigated focused beams, flexible wavefront engineering techniques also generate beams that propagate along predefined curved trajectories, such as Airy beams\cite{WavefrontEngi}. 
These curved beams exhibit unique self-accelerating and self-healing properties\cite{AirySurvOptica}, enabling them to effectively bypass obstacles and mitigate the impact of local blockages.
Moreover, unlike focused beams that concentrate energy around discrete focal points, curved beams maintain a continuous high-energy trajectory within a finite non-diffracting range. This spatially continuous beam structure has the potential to improve near-field coverage and reduce the beam training overhead, especially under limited codebook size constraints in practical systems.

\vspace{-0.3 cm}
\subsection{Related Works}
Based on the spherical wave propagation in the near field, most existing works generate focused beams by controlling the phase of each antenna element so that the radiated waves are coherently combined at a specific spatial focal point.  The distance-domain orthogonality of near-field focused beams was characterized in \cite{NFLDMA}, which motivates location division multiple access. The focused beam precoding for near-field multiuser multiple-input multiple-output (MIMO) systems was further investigated in \cite{NFbeamfocuing}. Although accurate beam focusing provides high beamforming gain, it also introduces new challenges for beam training and beam tracking\cite{NFbeammanagesur,NFbeamchallenge}. To reduce the training overhead, several works directly search or estimate the near-field beam parameters. The fast near-field beam training method proposed in \cite{Zhang2022FastNearField} decomposes the search into an angular search followed by a distance refinement. In \cite{Wu2024DFTNearField}, a DFT codebook-based method further exploits the structure of far-field beams to jointly infer the angle and range without constructing a full polar-domain codebook. Another line of work focuses on near-field codebook design, where polar-domain codebooks are commonly constructed by sampling both the angular and distance domains to enable beam focusing at different spatial locations. To avoid exhaustive search over the full polar-domain codebook, hierarchical near-field codebooks have been developed to support coarse-to-fine beam training~\cite{Lu2024HierarchicalNF}, while the sparse DFT codebook further reduces the number of beam measurements by exploiting array sparsity and beam-pattern structures~\cite{Zhou2025SparseDFT}. For wideband extremely large-scale MIMO systems, the near-field rainbow scheme leverages the beam-split effect to scan multiple spatial regions across different frequencies, thereby reducing the training overhead \cite{NFwideband}. Despite these advances, most existing codebooks are still designed based on point-focused beams. Consequently, their coverage performance remains highly dependent on focal-point sampling, and coverage gaps tend to emerge when the codebook size is limited.

Recently, curved beams have attracted growing attention as a promising alternative to conventional focused beams for near-field communications. The concept of curved beams originates from optics, where Airy beams were first identified as non-diffracting and self-accelerating wave packets associated with the Airy-function solution of the Schrödinger equation~\cite{1979BerryNonspreading}. To enable practical implementation, finite-energy Airy beams were subsequently developed by introducing an exponential truncation factor~\cite{Siviloglou2027finiteAiry} and later verified experimentally~\cite{Siviloglou2027observeAiry}. 
Owing to the optical-like propagation characteristics of mmWave and THz signals, the theory of Airy beams has gradually been extended to high-frequency wireless communications. Existing works have demonstrated that Airy beams can be generated by imposing cubic and focused phase profiles on the transmit wavefront, thereby enabling obstacle avoidance and enhanced coverage in partially blocked environments~\cite{Chen2025AiryBeamLearning}. To further simplify beam generation, caustic theory based approaches were proposed, where a $3/2$ phase pattern is applied to synthesize curved trajectories that closely match those of ideal Airy beams~\cite{OL2009phasepattern}, and the quasi-propagation-invariant property of caustic Airy beams was proved in \cite{CausticAiry}. Leveraging the large aperture and flexible phase control offered by modern antenna arrays, such curved beams can be efficiently generated through analog beamforming in the near field~\cite{Bendingbeamreview}. Furthermore, the beam trajectory is not limited to a parabola and can be generalized to a broad class of convex curves through appropriate phase design~\cite{PRLcovextraj}. These properties have motivated recent investigations of curved-beam transmission for mmWave and THz communications in the presence of blockages, where curved beams have been shown to improve coverage robustness and support quasi-line-of-sight connectivity~\cite{Guerboukha2024CurvingTHz,Chen2025AiryBeamLearning}. In addition, Airy beam-based codebooks were proposed for high-frequency band communications to facilitate beam alignment and beam management~\cite{HanchongTHZcodebook,Qin2026AiryBeamforming}.

\vspace{-0.3 cm}
\subsection{Motivations and Contributions}
Motivated by the capability of curved beams to provide continuous coverage in the near-field region, this paper investigates a novel curved beam codebook design for near-field communications. Unlike existing works  \cite{HanchongTHZcodebook} and \cite{Qin2026AiryBeamforming} that mainly focus on blockage avoidance scenarios, we develop a caustic-based beam construction framework for general near-field coverage. By analytically parameterizing the main-lobe trajectory through curvature coefficients and the rotation angle, we establish a tractable and direct basis for codebook sampling and efficient beam search. Instead of limiting our evaluation to specific blocked environments, we investigate the general coverage capabilities of curved beams in the near-field region. The main contributions of this paper are summarized as follows:
\begin{itemize}
	\item We develop a parameterized framework to characterize rotated curved beams with parabolic trajectories. Based on the caustic formation mechanism, we derive the theoretical phase expression to generate rotated curved beams and further obtain its closed-form approximation in the paraxial regime. The physical realizability condition and the finite non-diffracting propagation region are also analyzed.
	\item We construct a curved beam codebook for near-field communications. By analyzing the correlation of curved beam vectors with respect to the trajectory shape parameters and rotation angle, we develop sampling strategies for the beam parameters. The resulting codebook consists of multiple curvature clusters, each consisting of angular codewords with different rotation angles, enabling flexible coverage with a limited codebook size.
	\item We provide three beam search schemes for the proposed curved beam codebook. A hierarchical search scheme is developed by separating angular search and curvature refinement. In addition, location-aided and vision-aided search schemes are introduced to further reduce the beam training overhead by exploiting geometric information and visual information, respectively. The beam training complexity and effective data rate are also formulated to evaluate different schemes. 
	\item Our numerical results validate the analytical derivations and unveil that 1) the rotated curved beams exhibit a finite non-diffracting propagation range and their spatial coverage is asymmetric with respect to the propagation direction; 2) the proposed curved beam codebook provides more stable near-field coverage than conventional focused beam and steering beam codebooks; 3) the vision-aided and location-aided schemes effectively narrow the search space and reduce over-the-air beam measurements while maintaining reliable beam alignment, thereby improving the effective data rate.

\end{itemize}

\vspace{-0.2 cm}
\subsection{Organization}
The remainder of this paper is organized as follows. Section II introduces the system model for near-field curved beam communications and formulates the maximum received power problem for codeword selection. Section III presents the curved beam codebook design, including the generation of rotated curved beams, the correlation analysis of curved beam vectors, and the complete codebook construction procedure. Section~IV develops efficient beam search mechanisms, including hierarchical, location-aided, and vision-aided schemes, to reduce the beam training overhead. Section V provides simulation results to validate the proposed curved beam design and beam search schemes in comparison with baseline schemes. Finally, Section VI concludes the paper.


\vspace{-0.2 cm}
\section{System Model and Problem Formulation}
\subsection{System Model}
\begin{figure}[t!]
	\centering
	\includegraphics[width= 2.6 in]{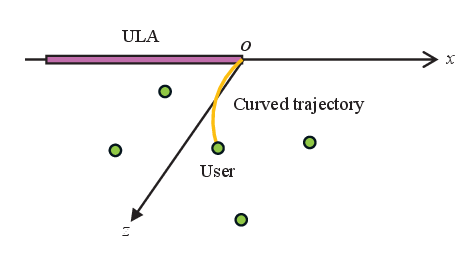}
	\caption{System model. }\label{figure: system model}
	\vspace{-0.3 cm}
\end{figure}

As shown in Fig. \ref{figure: system model}, we consider a downlink mmWave communication scenario in the $x$-$z$ plane. A base station (BS) serves single-antenna users located in the positive $z$-axis region. Specifically, the BS is equipped with a single radio frequency chain and a uniform linear array (ULA) of $N$ antenna elements separated by a spacing $d$. The ULA is deployed along the negative $x$-axis, with its top element positioned at the origin. 
We assume that the BS generates a curved beam to serve one user per time slot.

To reduce the beam search complexity, the BS adopts a codebook-based analog beamforming scheme. The predefined codebook $\mathcal{W}$ consists of $|\mathcal{W}|$ beamforming vectors, i.e., codewords. The $i$-th codeword $\mathbf{f}_i \in \mathcal{W}$ is given by
\begin{align}
	\mathbf{f}_i =
	\frac{1}{\sqrt{N}}
	\begin{bmatrix}
		e^{j\phi_{i,1}}, \dots, e^{j\phi_{i,N}}
	\end{bmatrix}^{\mathrm T},
\end{align}
where $\phi_{i,n}$ is the analog phase shift applied at the $n$-th antenna for the $i$-th codeword.

Consider the free-space transmission in the near field, the channel gain between the $n$-th antenna and the target user located at $\mathbf{p}(x,z)$ is given by the Green's function
\begin{align}\label{eq: channel gain}
	h_n = \frac{A_e \exp(jk_0 r_n)}{4\pi r_n},
\end{align}
where $r_n = \sqrt{z^2 + (x-\xi_n)^2}$ is the distance between the $n$-th antenna and the user, and $\xi_n$ denotes the $x$-axis coordinate of the $n$-th antenna. $A_e$ is the effective aperture area of each transmitted antenna element. $k_0 = 2\pi/ \lambda$ is the wavenumber, and $\lambda$ is the wavelength.

\vspace{-0.2 cm}
\subsection{Problem Formulation}
Based on the predefined codebook $\mathcal{W}$, the BS selects the serving codeword according to the maximum received power strategy. For fixed transmit power and noise power, maximizing the received power is equivalent to maximizing the achievable rate. Let $\mathbf{h} = [h_1,\dots,h_N] ^{\mathrm T}$ denote the near-field channel vector from the ULA to the target user. When the codeword $\mathbf{f}_i$ is adopted, the received signal is given by
\begin{align}
	y_i = \sqrt{P_0}\mathbf{h}^{\mathrm H}\mathbf{f}_i s_0 + n_0,
\end{align}
where $P_0$ is the transmit power at the BS, ${s_0}$ is the transmitted symbol with unit power, and $n_0$ denotes the additive white Gaussian noise.

Accordingly, the optimal codeword is selected as
\begin{align}
	\mathbf{f}^\star = \mathop{\arg\max}\limits_{\mathbf{f}_i \in \mathcal{W}}  P_0 \left|{\bf h}^{\mathrm H}  \mathbf{f}_i   \right|^2.
\end{align}

\vspace{-0.3 cm}
\section{Curved Beam Codebook Design}
Similar to the directional persistence of far-field steering beams, the peak intensity of a curved beam propagates along a defined trajectory. This characteristic motivates the construction of a codebook comprising multiple curved beams with different steering angles. In this section, we first analyze the relationship between the ULA phase profile and the generated curved beam pattern. Subsequently, we propose a criterion for determining the codebook based on a correlation analysis of the curved beam vectors. Finally, we present the complete construction procedure of the proposed curved beam codebook.

\vspace{-0.3 cm}
\subsection{Generation of Rotated Curved Beams}
We define parent beam vectors as the baseline codewords, from which the entire codebook is derived through a series of rotation transformations. In this paper, we consider that the codebook comprises several clusters of codewords, and each cluster of codewords is generated from a parent beam vector following a parabolic trajectory. The trajectory of a parent beam is given by
\begin{align}
	x=f(z)=\alpha z^2 + \beta z,
\end{align}
where the trajectory shape parameters $\alpha$ and $\beta$ distinctively govern the spatial propagation dynamics. In particular, the curvature coefficient $\alpha>0$ determines the convexity and bending rate of the trajectory, while $\beta$ specifies the initial slope of the trajectory at the array aperture.

Each codeword within a cluster is obtained by rotating the parent beam counterclockwise around the origin $o$ by an angle $\theta$. Consequently, any curved beam in the codebook is uniquely characterized by a set of ${\bf \Upsilon} = \left\{\alpha, \beta, \theta \right\}$. As noted in \cite{Waveana, Marcocaustic}, the curved propagation trajectory manifests as a caustic of rays emitted from the antenna array, rather than being a result of local wave dynamics along the path. Specifically, a caustic is defined as the envelope of a family of rays, where each ray is tangent to the envelope. As such, by leveraging the geometric relationship between the emitted rays and the caustic trajectory, we are able to obtain the theoretical beam vector for the predefined parameter set ${\bf \Upsilon}$.

 \begin{theorem}\label{theory: rbeam}
 For a curved beam characterized by the parameter set ${\bf \Upsilon} = \left\{\alpha, \beta, \theta \right\}$, the phase required at the antenna element located at $\xi$ is derived as
 \begin{align}
 	\Phi(\xi;{\bf \Upsilon}) =\int_0^\xi  k_0 \frac{\eta(x,{\bf \Upsilon}) \cos\theta + \sin\theta}{\sqrt{1+ \eta^2(x,{\bf \Upsilon})} } dx,
 \end{align}
 where $\eta(x,{\bf \Upsilon})$ is expressed as
 \begin{align}\label{eq: tangent theta}
 	\eta(x,{\bf \Upsilon}) &= 2 \sqrt{\alpha^2 x^2\sin^2 \theta + \alpha x (\beta\sin \theta - \cos\theta) } \nonumber \\
 	&+ \beta + 2\alpha x \sin\theta.
 \end{align}
 \end{theorem}
 \begin{IEEEproof}
 	Please see Appendix~A for details.
 \end{IEEEproof}
 \begin{remark}
 	The conventional far-field steering beam can be regarded as an asymptotic special case of the proposed curved beam when $\alpha\to 0$. Therefore, by including small curvature coefficients, the proposed curved beam codebook is able to naturally incorporate far-field steering beams and provide a unified framework for both near-field and far-field coverage.
 \end{remark}
 
 \begin{corollary}\label{c: feasible angle}
 	To ensure the physical realizability of the generated beam, the feasible range for the rotation angle $\theta$ is constrained as follows
 	\begin{align}
 		\theta \in \begin{cases} 
 			(-\frac{\pi}{2},\arctan\frac{1}{\beta}], & \beta>0 \\ 
 			(-\frac{\pi}{2},\frac{\pi}{2}), & \beta=0 \\
 			[\arctan\frac{1}{\beta},\frac{\pi}{2}), & \beta<0. \end{cases}
 	\end{align}
 \end{corollary}
 \begin{IEEEproof}
 	For the curved beam to be physically realizable starting from the origin, the local slope of the trajectory is real-valued. Specifically, in \eqref{eq: tangent theta}, the term inside the square root should be non-negative. Consider the requirement that the beam is generated at the origin, the following condition needs to be satisfied
 	\begin{align}\label{eq: feasible theta}
 		\beta\sin \theta - \cos\theta \leq 0.
 	\end{align}
 	
 	Since the antenna array radiates into the forward region, $\cos \theta \geq 0$ always holds. By solving the inequality above for different regimes of $\beta$, we obtain the feasible regions for $\theta$ as defined in the corollary.
 \end{IEEEproof}
 
 \begin{remark}
 The parameter $\beta$ affects the physically realizable range of the rotation angle $\theta$. Setting $\beta=0$ maximizes the feasible angular coverage, allowing the curved beam to be steered over the entire forward half-space. However, in scenarios with obstacles, a nonzero $\beta$ can provide additional flexibility to adjust the initial beam trajectory, which may help the beam bypass specific blockages.	
 \end{remark}

 The non-diffraction property of the curved beam is sustained by the constructive interference of rays within the caustic region. The maximum propagation distance that the beam remains non-diffracting is limited by the boundary of the antenna array, which is provided in the following proposition.
 \begin{proposition}\label{pro: non-difracting}
 Consider a finite antenna array of length $L$. Let $B_{out}$ denote the onset point of diffraction broadening for the curved beam, and the $z$-coordinate of this point is expressed as a function of $L$
 \begin{equation}
 	z_{B_{out}}(L) = f_{z,\theta} \left(-L \sin\theta + \sqrt{{y}(L, \theta)} \right) ,
 \end{equation}
 where ${y}(L, \theta) = L^2\sin^2 \theta - \frac {L}{\alpha}(\beta\sin \theta - \cos\theta)$ and $f_{z,\theta}(x)$ accounts for the $z$-coordinate resulting from a rotation around the origin by an angle $\theta$, defined as
 \begin{align}\label{eq: z rotate}
 	f_{z,\theta}(x) = -\alpha x^2 \sin\theta  + (\cos \theta - \beta \sin\theta) x.
 \end{align}
 \end{proposition}
 
 \begin{IEEEproof}
 The non-diffraction range is geometrically bounded by the ray emitted from the bottom of the array. In particular, the boundary point $B_{out}$ is determined by the intersection of the caustic curve and the marginal ray. Refer to the proof of {\bf Theorem \ref{theory: rbeam}} , we denote the tangent angle at $B_{out}$ is $\theta_L = \theta_0 + \theta$, where $\theta_0 $ and $\theta$ are the tangent angle in the coordinate system before rotation and the rotation angle, respectively. Based on the geometric relationship, we have $\tan \theta_0  = 2 \alpha z_0 + \beta$, where $z_0$ is the $z$-coordinate of $B_{out}$ in the pre-rotation coordinate system. Consequently, the $z_0$ can be expressed as
 \begin{align}\label{eq: z0}
 	z_0 = -L \sin\theta  + \sqrt{L^2\sin^2 \theta - \frac{L}{\alpha } (\beta\sin \theta - \cos\theta) }.
 \end{align}
 	
 Afterwards, by applying the rotation transformation shown in \eqref{eq: rotation equation} to $z_0$, the value of $z_{B_{out}}(L)$ can be calculated.
 \end{IEEEproof}

  \begin{corollary}
 As the antenna array aperture approaches infinity, i.e., $L \to \infty$, the non-diffraction propagation distance $z_{B_{out}}$ can be derived as 
  \begin{align}\label{eq: non-diff inf}
  	z_{B_{out}, \infty} = \begin{cases} 
  		f_{z,\theta} \left( \frac{\cot\theta  - \beta }{2\alpha} \right), & \theta>0 \\ 
  		+ \infty, & \theta \le 0 \end{cases}
  \end{align}
  where $\theta$ is within the feasible angular domain.
  \end{corollary}
  
  \begin{IEEEproof}
  Recalling that $z_{B_{out}}$ is obtained via the rotation transformation of $z_0$ in \eqref{eq: z0}, we first focus on the value of $z_0$ in the limiting case $L \to \infty$, and define $z_{0,\infty} = \lim_{L \to \infty} z_0 $. 
  For $\theta \le 0$, it is evident that $z_{0,\infty} \to +\infty$. For $\theta > 0$, we denote $A = L^2\sin^2 \theta - \frac {L}{\alpha}(\beta\sin \theta - \cos\theta)$ and $B = L \sin\theta$,
  and the limit $z_{0,\infty}$ is expressed as
  \begin{align}
  z_{0,\infty} &= \lim_{L \to \infty} \frac{A - B^2}{\sqrt{A}+B} \nonumber \\
  &= \frac{- (\beta\sin \theta - \cos\theta) }{2 \sin \theta}.
  \end{align}
  
  Then \eqref{eq: non-diff inf} is obtained by applying the transformation $f_{z,\theta}(z_{0,\infty})$.
  \end{IEEEproof}

 \begin{remark}
 The size of array aperture, beam parameters, and effective coverage depth are geometrically coupled. Hence, the curved beam parameters should be carefully designed according to the finite array size and target user location to prevent undesired diffraction broadening before reaching the receiver.
 \end{remark}

 Moreover, under the condition that the wavefront propagation stays nearly aligned with the $z$-axis, i.e., the tangent angle along the curved trajectory remains quite small, the paraxial approximation is valid. In this case, the phase required to generate the desired curved trajectory can be derived in closed-form expressions shown as follows. 
 \begin{proposition}\label{Pro: phase cf}
 Within the paraxial regime, the phase profile for a parent beam vector $\Phi_p (\xi;{\bf \Upsilon}) = \Phi(\xi;\theta=0)$ is given by
 \begin{align}
 	\Phi_p (\xi;{\bf \Upsilon}) = k_0 \beta \xi - \frac{4}{3}k_0\sqrt{-\alpha \xi^3} + C_0,
 \end{align}
 where $C_0$ can be an arbitrary constant.
 
 For a general rotated beam with $\theta \neq 0$, the phase distribution $\Phi_g (\xi;{\bf \Upsilon}) = \Phi(\xi;\theta\neq 0)$ is expressed as
 \begin{align}\label{eq: phase cf g}
 	\Phi_g (\xi;{\bf \Upsilon}) &= k_0 \left( \beta \cos\theta + \sin\theta \right) \xi + k_0A  \cos\theta\xi^2   \nonumber \\
 	&  - \frac{k_0 B^2 \cos\theta}{4 |A|^3} \ln \left|\left|A\right|\left( \xi + \frac{B}{2A^2} \right)  + \sqrt{A^2\xi^2+ B \xi}   \right| \nonumber \\
 	&+ k_0  \cos\theta\left( \xi + \frac{B}{2A^2} \right)\sqrt{A^2\xi^2+ B \xi} +C_0 ,
 \end{align}
 where $A = \alpha \sin\theta$ and $B = \alpha(\beta\sin \theta - \cos\theta)$. 
 \end{proposition}
 \begin{IEEEproof}
 	Please see Appendix~B for details.
 \end{IEEEproof}


\subsection{Correlation Analysis of Curved Beam Vectors}
	\vspace{-0.2 cm}
This subsection focuses on the spatial correlation of different curved beam vectors in the paraxial regime. In near-field communication, since the aperture of the ULA is typically much smaller than the transmission distance, the paraxial assumption generally holds. 

The correlation is inherently determined by the phase difference across the array aperture. For two beamforming vectors $\mathbf{f}_m$ and $\mathbf{f}_n$, defined by the parameter sets ${\bf \Upsilon}_m$ and ${\bf \Upsilon}_n$ respectively, the correlation function is formulated as
\begin{align}\label{eq: def corrl}
	C({\bf \Upsilon}_m,{\bf \Upsilon}_n)
	&= \left|
	\mathbf{f}_m^{\mathrm H}
	\mathbf{f}_n
	\right| \nonumber \\
	&= \left|
	\frac{1}{N}
	\sum_{t=1}^{N}
	e^{j\left[\Phi(\xi_t;{\bf \Upsilon}_m)-\Phi(\xi_t;{\bf \Upsilon}_n)\right]}
	\right|.
\end{align}

From {\bf Proposition \ref{Pro: phase cf}}, the parameters $\alpha$, $\beta$, and $\theta$ are highly coupled, making a joint closed-form evaluation of the correlation analytically intractable. To investigatethe impact of individual beam parameters, we adopt a decoupled analytical approach. First, we evaluate the correlation between two parent beams where $\theta=0$ to isolate the effects of $\alpha$ and $\beta$. Subsequently, we fix $\alpha$ and $\beta$ to evaluate the sensitivity of the correlation with respect to the rotation angle $\theta$.

\subsubsection{Correlation with respect to $\alpha$}
For parent beam vectors, the correlation expression simplifies to
\begin{align}\label{eq: def corrl parent}
	&C({\bf \Upsilon}_{m},{\bf \Upsilon}_{n}) \nonumber \\
	&= \left| \frac{1}{N} \sum_{t=1}^{N}
	e^{j\left[\Phi(\xi_t;\alpha_n,\beta_n)-\Phi(\xi_t;\alpha_m,\beta_m)\right]} \right| \nonumber \\
	&= \frac{1}{N}
	\left|\sum_{t=1}^N e^ { jk_0 \left( (\beta_n - \beta_m)\xi_t - \frac{4}{3} (\sqrt{\alpha_n} - \sqrt{\alpha_m}) \sqrt{- \xi_t^3} \right) } \right| \nonumber \\
	&= \frac{1}{N}
	\left|\sum_{t=0}^{N-1} e^ { jk_0 \left( (\beta_m - \beta_n)td + \frac{4}{3} (\sqrt{\alpha_m} - \sqrt{\alpha_n}) \sqrt{t^3d^3} \right) } \right|.
\end{align}

Assuming a fixed $\beta$, i.e., $\beta_m = \beta_n$ holds. The beam correlation as a function of $\alpha$ becomes
\begin{align}
	C_{\alpha_m, \alpha_n} &= \frac{1}{N}
	\left|\sum_{t=0}^{N-1} e^ { jk_0 \frac{4}{3} (\sqrt{\alpha_m} - \sqrt{\alpha_n}) \sqrt{t^3d^3} }  \right| \nonumber \\
	&\overset{(a)}{\approx} \frac{1}{N}
	\left|\int_0^{N-1} e^ { jk_0 \frac{4}{3} (\sqrt{\alpha_m} - \sqrt{\alpha_n}) \sqrt{t^3d^3} } dt \right| \nonumber \\
	&\overset{(b)}{=} \left| \frac{\gamma\left( \frac{2}{3}, -j \frac{4}{3} k_0  L^{3/2} \Delta\tilde{\alpha} \right) }{ Nd \left( \sqrt{6} k_0 \Delta\tilde{\alpha} \right)^{2/3} }  \right|,
\end{align}
where $L = Nd$ and $\Delta\tilde{\alpha} = \sqrt{\alpha_m}-\sqrt{\alpha_n} $. The step $(a)$ follows from the continuous approximation of the discrete sum for a large number of antennas $N$. $(b)$ is obtained via variable substitution and the definition of the lower incomplete Gamma function $\gamma(s, z) = \int_0^z x^{s-1} e^{-x} dx$.

\subsubsection{Correlation with respect to $\beta$}
Next, we fix $\alpha_m=\alpha_n$ and isolate the effect of $\beta$. According to \eqref{eq: def corrl parent}, the beam correlation with respect to $\beta$ reduces to
\begin{align}
	C_{\beta_m, \beta_n} &= \frac{1}{N}
	\left|\sum_{t=0}^{N-1} e^ { jk_0 (\beta_m - \beta_n)td } \right|\nonumber \\
	&= \left| \frac{\sin\left( \frac{k_0d N \Delta\beta}{2} \right) }{ N  \sin\left( \frac{k_0d \Delta\beta }{2} \right) } \right|.
\end{align}
where $\Delta\beta=\beta_m-\beta_n$.

\subsubsection{Correlation with respect to $\theta$}
Because the non-polynomial structure of the general phase function \eqref{eq: phase cf g} makes it difficult to obtain a closed-form correlation expression, we resort to a first-order perturbation analysis to evaluate the correlation with respect to $\theta$. For a sufficiently small angular variation $ \Delta\theta$, the phase difference can be approximated via a first-order Taylor expansion as
\begin{align}
	\Delta\Phi(\xi;{\bf \Upsilon})
	\approx
	\frac{\partial\Phi(\xi;{\bf \Upsilon})}{\partial\theta}
	\Delta\theta.
\end{align}

Accordingly, by locally linearizing the phase function with respect to $ \theta$, the correlation can be approximated as an integral over the aperture, which is efficiently evaluated numerically
\begin{align}
	C_{\theta}(\Delta\theta) \approx \left| \frac{1}{L} \int_{-L}^{0} \exp\left( j \frac{\partial\Phi(\xi)}{\partial\theta} \Delta\theta \right) \mathrm{d}x \right|.
\end{align}

\begin{figure}[t]
	\centering
	\includegraphics[width= 2.9 in]{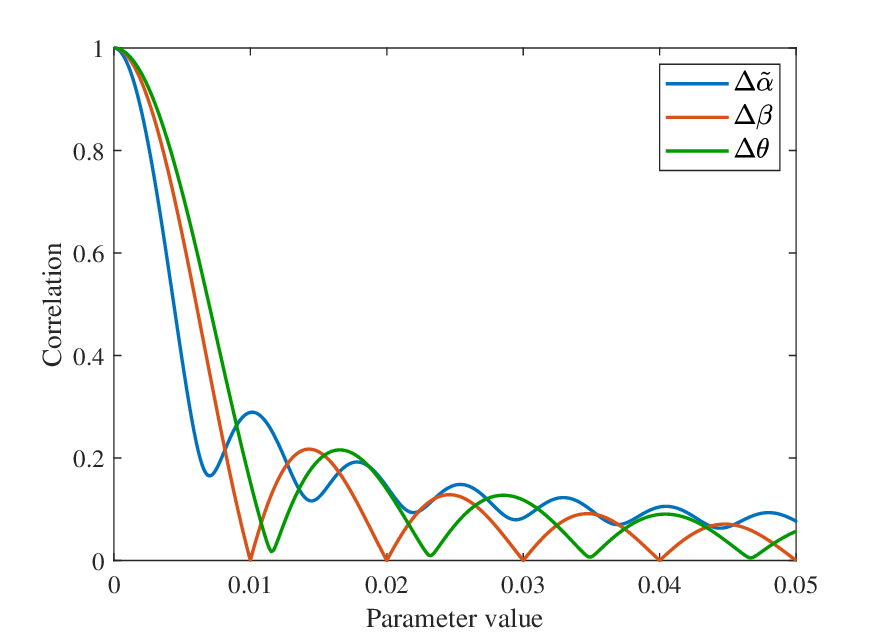}
	\caption{Correlation functions of parameters $\Delta \tilde{\alpha}$, $\Delta \beta$ and $\Delta \theta$. }\label{figure: cor}
	\vspace{-0.3 cm}
\end{figure}

Fig. \ref{figure: cor} illustrates the correlation decay corresponding to the variation of $\Delta\tilde{\alpha}$, $\Delta\beta$, and $\Delta\theta$. The distinct correlation patterns can be attributed to the different phase variations induced across the aperture. In particular, $\Delta\tilde{\alpha}$ generates a nonlinear phase term proportional to $(-\xi)^{3/2}$, resulting in a smooth, non-periodic correlation decay governed by the incomplete Gamma function. In contrast, $\Delta\beta$ introduce linear phase variations, giving rise to sinc-like correlation profiles with well-defined main lobes and regularly spaced nulls. Moreover, the $\Delta\theta$ curve exhibits a behavior similar to that of $\Delta\beta$. This observation suggests that for small angular perturbations, the induced phase variation across the aperture is approximately linear.

\vspace{-0.2 cm}
\subsection{Curved Beam Codebook Construction}
In this subsection, we construct the curved-beam codebook based on the spatial correlation characteristics analyzed above. The feasible parameter ranges are determined by the spatial distribution of target users and the desired coverage in the considered scenario. Let $[\alpha_{\min}, \alpha_{\max}]$ and $[\theta_{\min}, \theta_{\max}]$ denote the admissible range of the curvature coefficient and rotation angle, respectively.

To simplify the codebook structure and reduce the beam training overhead, we fix $\beta = 0$ for all codewords. In the free space, $\beta$ plays a role similar to the spatial angle. Therefore, fixing it effectively reduces the dimensionality of the parameter space without severely compromising coverage. The discretizations of the remaining parameters, $\alpha$ and $\theta$, are designed as follows.

\subsubsection{Sampling strategy for $\alpha$}
The analytical expression of $C_{\alpha_m, \alpha_n}$ indicates that the beam similarity is fundamentally governed by the spacing in the $\sqrt{\alpha}$ domain rather than the direct $\alpha$ domain. Therefore, we define $\tilde{\alpha} = \sqrt{\alpha}$ and perform uniform sampling in the $\tilde{\alpha}$ domain. The sampling interval $s_{\tilde{\alpha}}$ is determined by the width of the first main lobe, measured from $\Delta\tilde{\alpha}=0$ to the first local minimum. Mapping the uniformly sampled points back to the $\alpha$ domain yields the discrete curvature set
\begin{align}
	\alpha_j = \left( \tilde{\alpha}_{\min} + (j-1)s_{\tilde{\alpha}} \right)^2, 
\end{align}
which forms the initial curvature coefficient set $\mathcal{A}_0 = \{\alpha_1, \alpha_2, \ldots, \alpha_{\tilde{J}_{\alpha}}\}$. To effectively manage the  codebook size, a downsampling procedure is applied to $\mathcal{A}_0$. The resulting decimated sampling set $\mathcal{A}$ is defined as
\begin{align}
	\mathcal{A} = \{ \alpha_m \mid m = (n-1)K_d + \delta, \,\, n=1,2, \dots, \tilde{J}_{\alpha} \},
\end{align}
where $K_d$ represents the downsampling factor and $\delta$ denotes the initial index offset. By appropriately adjusting $K_d$ and $\delta$, the size of the curvature coefficient set $|\mathcal{A} | = J_{\alpha}$ can be elegantly tailored to satisfy diverse system overhead and latency constraints.

\subsubsection{Sampling strategy for $\theta$}
For the rotation angle $\theta$, the correlation is evaluated numerically based on the first-order linearization. Since the initial value of $\alpha$ has a negligible impact on the main-lobe width of $C_{\theta}(\Delta\theta)$, we adopt a dynamic, incremental sampling procedure. Starting from $\theta_{\min}$, the local correlation curve is numerically evaluated at the current angle $\theta_k$ to extract the null-to-null width of its first main lobe as the local step size $s_{\theta,k}$. The next sampling point is then determined as 
\begin{align}
\theta_{k+1} = \theta_k + s_{\theta,k}.
\end{align}

This process is repeated sequentially to form a non-uniform angular grid $\Theta = \{\theta_1, \theta_2, \ldots, \theta_{J_{\theta}}\}$.

Since the curvature parameter $\alpha$ and the rotation angle $\theta$ are sampled independently, the complete parameter space is obtained via their Cartesian product $\mathcal{P} = \mathcal{A} \times \Theta$. For each parameter pair $(\alpha_i, \theta_k) \in \mathcal{P}$, the corresponding beamforming vector $\mathbf{f}(\alpha_i, \theta_k) \in \mathbb{C}^{N \times 1}$ is generated. The detailed procedure is summarized in {\bf Algorithm \ref{alg:con_codebook}}. In specific, the final curved-beam codebook is constructed as
\begin{align}
	\mathcal{W} = \left\{ \mathbf{f}(\alpha_i, \theta_k) \mid i \in \{1,\dots,J_\alpha\}, k \in \{1,\dots,J_\theta\} \right\},
\end{align}
yielding a total of $|\mathcal{W}| = J_{\alpha} J_{\theta}$ codewords.

\begin{algorithm}[t]
	\caption{Construction of the Curved Beam Codebook}
	\label{alg:con_codebook}
	\begin{algorithmic}[1]
		
		\Require
		Curvature coefficient range
		$[\alpha_{\min},\alpha_{\max}]$;
		rotation angle range
		$[\theta_{\min},\theta_{\max}]$
		
		\Ensure
		Curved-beam codebook $\mathcal W$
		
		\State Calculate the curvature sampling interval
		$s_{\tilde{\alpha}}$
		from the main-lobe width of
		$C_{\alpha_m,\alpha_n}$
		
		\State Generate the initial curvature coefficient set
		$\mathcal{ A}_0=
		[\alpha_{\min},\alpha_{\max}]
		\cap  \left\{ \left( \sqrt{\alpha_{\min}}
			+j s_{\tilde{\alpha}} \right)^2
			\middle| j\ge 0 \right\}$
			
		\State Downsample $\mathcal A_0$
		to obtain $\mathcal A$
		
		\State Initialize
		$\Theta=\emptyset$ and $\theta=\theta_{\min}$
		
		\While{$\theta \le \theta_{\max}$}
		
		\State Update the rotation angle set
		$\Theta = \Theta \cup {\theta}$
		
		\State Calculate the rotation angle sampling interval $s_{\theta}$ from $C_{\theta}(\Delta\theta)$
		
		\State Update the rotation angle value $\theta = \theta+s_{\theta}$
		
		\EndWhile
		
		\State Construct the codebook: $\mathcal{W} = \left\{ \mathbf{f}(\alpha, \theta) \mid \alpha \in \mathcal{A}, \theta \in \Theta \right\}$
		
		\State Return $\mathcal W$
		
	\end{algorithmic}
\end{algorithm}

\section{Curved Beam Search Scheme}
Based on the constructed curved beam codebook, this section presents several beam search schemes for selecting the serving codeword with the highest received power. We then introduce two performance metrics to evaluate their beam training overhead and data transmission performance.
\vspace{-0.3 cm}
\subsection{Hierarchical Curved Beam Search Scheme}
For mmWave communications in the near-field region, the large number of antennas and the two-dimensional beam parameter space lead to a large curved beam codebook. As a result, exhaustive beam training over the entire codebook incurs an prohibitively high overhead. To reduce the training cost, we provide a hierarchical search scheme. As discussed in Section III, the curved beam is characterized by the rotation angle $\theta$ and the curvature coefficient $\alpha$. The parameter $\theta$ determines the beam direction, while $\alpha$ governs the beam curvature. Based on their different roles, the joint parameter search can be decomposed into two stages. 

In the first stage, the BS searches for the most promising transmission directions. The curvature parameter is temporarily fixed to its minimum available value in the codebook, i.e., $\alpha_0 = \alpha_{\min}$. Since a smaller curvature coefficient corresponds to a beam with wider coverage, this setting is used for the initial angular search. The BS sequentially probes the target user using the subset of codewords $\{ \mathbf{f}(\alpha_{\min}, \theta_k) \mid \theta_k \in \Theta \}$. Based on the measured received power, the target user ranks the probed beams and feeds back the indices of the top-$K$ angular candidates that yield the strongest responses. Let $\Theta_K \subset \Theta$ denote the set of these $K$ selected candidate angles.

In the second stage, a precise curvature refinement is executed to finalize the beam selection. For each of the $K$ selected angular candidates, the BS performs a sweep over the curvature parameter $\alpha$ using the corresponding sub-codebook $\{ \mathbf{f}(\alpha_i, \theta_k) \mid \alpha_i \in \mathcal{A} \}$. This step adjusts the beam curvature according to the user location. Among all the $K \times |\mathcal{A}|$ candidate codewords evaluated during this refinement phase, the one achieving the maximum received power is selected as the final serving codeword. The optimal parameter pair $(\alpha^\star, \theta^\star)$ is determined by
\begin{align}
	(\alpha^\star, \theta^\star) = \mathop{\arg\max}\limits_{\alpha \in \mathcal{A}, \, \theta \in \Theta_K}  P_0  \left|{\bf h}^{\mathrm H}  \mathbf{f}(\alpha, \theta)   \right|^2 . 
\end{align}

The associated codeword $\mathbf{f}(\alpha^\star, \theta^\star)$ determines the optimal curved trajectory for subsequent data transmission.

\vspace{-0.3 cm}
\subsection{Location-Aided Curved Beam Search Scheme}

In practical systems, the BS may obtain an approximate user location $\mathbf p_u(x_u,z_u)$ through positioning, sensing, or other location-aware network functionalities. With such location information, the beam training overhead can be further reduced by exploiting the spatial characteristics of curved beams. To this end, we propose a location-aided beam search scheme that uses geometric proximity to guide beam selection.

For a codeword parameterized by $(\alpha, \theta)$, the corresponding curved trajectory is given by
\begin{align}
	\mathbf{C}(z; \alpha, \theta) = \big( f(z; \alpha, \theta), z \big),
\end{align}
where $z \in [0, z_{\max}]$ and $z_{\max}$ denotes the maximum propagation range of interest. The squared distance between the user and a point on the caustic is defined as
\begin{align}
	D(z; \alpha, \theta) = \left\| \mathbf{C}(z; \alpha, \theta) - \mathbf{p}_u \right\|^2.
\end{align}

The minimum distance associated with the beam is then given by
\begin{align}
	D_{\min}(\alpha, \theta) = \min_{z \in [0, z_{\max}]} D(z; \alpha, \theta).
\end{align}

Since the caustic trajectory represents the path along which the beam energy is concentrated, a smaller $D_{\min}(\alpha,\theta)$ generally indicates better alignment between the beam and the user location. Consequently, $D_{\min}(\alpha,\theta)$ can be used as a geometry-based metric for beam selection.

Using the estimated user location $\mathbf{p}_u$, the BS first calculates $D_{\min}(\alpha_i,\theta_k)$ for all codewords $\mathbf{f}(\alpha_i,\theta_k)$ in the codebook and ranks them in ascending order. The top-$M$ codewords with the smallest distances are selected to form a reduced candidate set. Beam training is then performed only within this set. Specifically, the BS sequentially transmits pilot signals using the selected candidate beams, and the user measures the corresponding received powers. The beam achieving the highest received power is finally selected as the serving beam.

\vspace{-0.3 cm}
\subsection{Vision-Aided Curved Beam Search Scheme}
To further reduce the beam training overhead, we consider a vision-aided beam search scheme. In specific, a camera mounted at the BS captures images of the user and the surrounding environment. Based on the captured images, a neural network estimates a candidate angular region for beam search, thereby reducing the search space of the curved beam codebook.

Rather than directly estimating a single rotation angle, we model the optimal angle $\theta$ as a conditional probability distribution based on the input image. We employ a convolutional neural network (CNN) featuring a ResNet-18 backbone as the visual feature extractor to process the captured environmental image $I$. Through a designed multilayer perceptron (MLP), the output layer generates a 2D vector $[\mu, s]$. Here, $\mu$ represents the inferred mean of the optimal angle, and the estimated standard deviation is obtained via the Softplus activation $\sigma = \ln(1 + \exp(s))$. Accordingly, the conditional distribution of the optimal angle is modeled as $p(\theta \mid I) = \mathcal{N}(\mu, \sigma^2)$. This formulation enables the network to estimate both the most likely rotation angle and the associated recognition uncertainty.

To jointly learn angle estimation and uncertainty quantification, the network is trained using the negative log-likelihood loss. To avoid overly large uncertainty estimates, a regularization term is introduced, yielding
\begin{align}
	\mathcal{L} = \frac{(\theta^\star - \mu)^2}{2\sigma^2} + \log \sigma + \lambda \sigma,
\end{align}
where $\theta^\star$ is the ground-truth optimal angle and $\lambda$ is a penalty coefficient.

During online operation, the trained model outputs the distribution parameters $(\mu, \sigma)$ for each captured image. Based on the estimated uncertainty, a candidate angular region is constructed as
\begin{align}
	\Theta_{\text{sub}} = \{ \theta \mid \theta \in [\mu - b\sigma, \mu + b\sigma] \},
\end{align}
where $b$ is the confidence coefficient. The corresponding curved beam sub-codebook is then formed as
\begin{align}
	\mathcal{W}_{\text{sub}} =  \left\{
	\mathbf{f}(\alpha,\theta) \, \middle| \,
	\alpha\in\mathcal{ A},\;
	\theta\in\Theta_{\rm sub}
	\right\}.
\end{align} 

Beam training is performed over $\mathcal{W} _{\text{sub}}$, and the beam with the highest received power is selected for data transmission.

\vspace{-0.3 cm}
\subsection{Performance Metrics of Beam Search Schemes}
The proposed curved beam codebook can be combined with different beam search schemes to select the codeword with the highest received power for data transmission. To compare these schemes, we use beam training complexity and effective data rate as the performance metrics.

\begin{figure*}[t!]
	\centering
	\subfigure[Curved beam structure]{\includegraphics[width=2.4in]{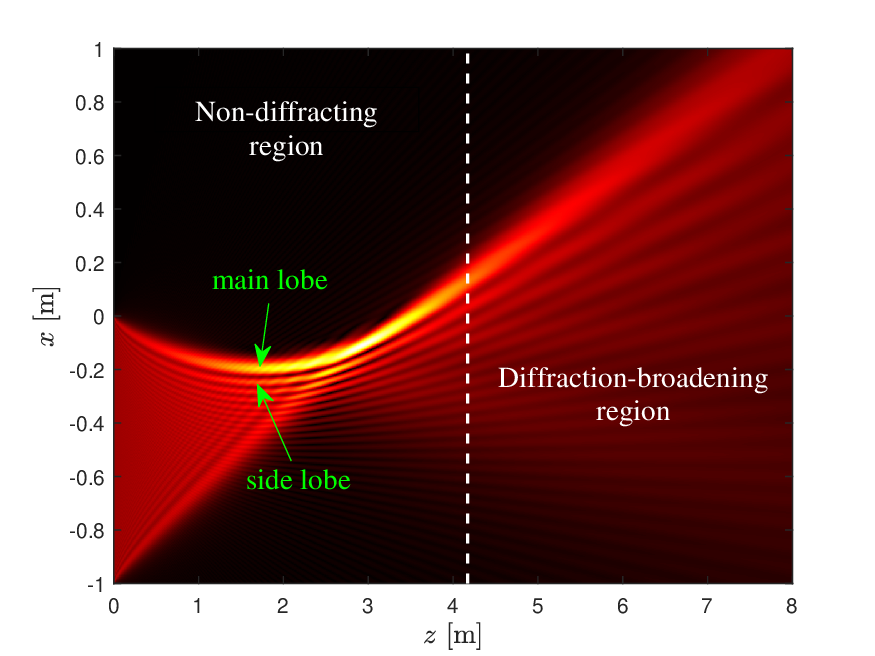}
		\label{a}}
	\hspace{-0.2in}
	\subfigure[Validation of phase distribution]{\includegraphics[width=2.31in]{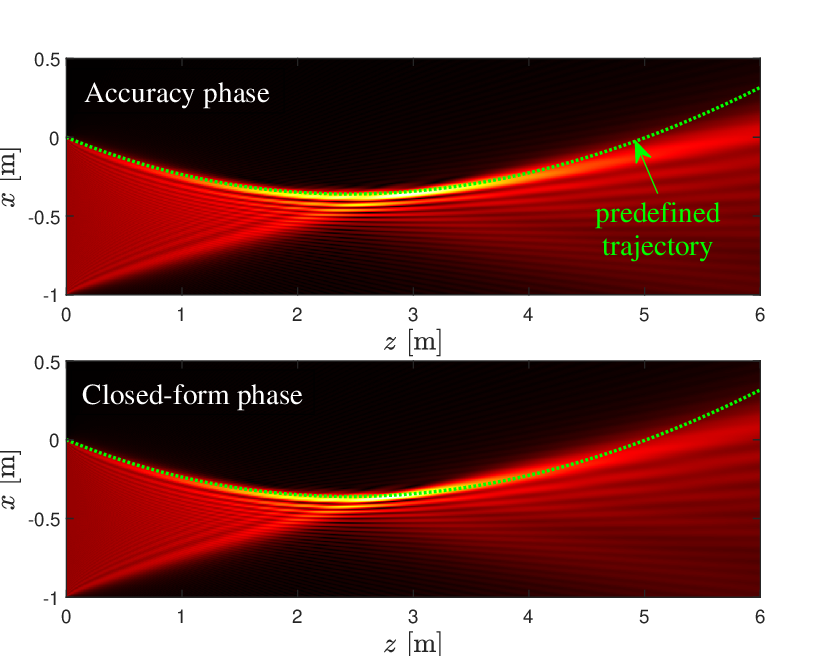}
		\label{b}}
	\hspace{-0.2in}
	\subfigure[Non-diffracting transmission region]{\includegraphics[width=2.4in]{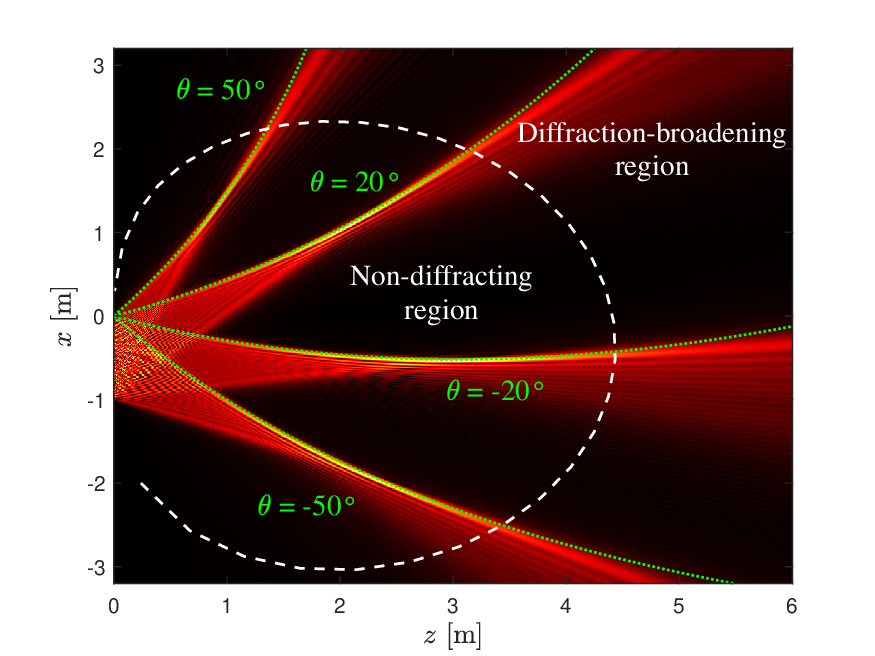}
		\label{c}}
	\caption{Radiation patterns of rotated curved beams with $\alpha = 0.06$.
	}
	\label{fig: radiation pattern}
	\vspace{-0.2 cm}
\end{figure*}
\subsubsection{Beam training complexity}
The beam training complexity is evaluated by the number of over-the-air beam measurements. Exhaustive search tests all codewords in the two-dimensional codebook, resulting in a complexity of $J_\alpha J_\theta$. The hierarchical search first scans all $J_\theta$ angular codewords with a fixed curvature coefficient to select the top-$K$ candidate angles, and then searches over $J_\alpha$ curvature codewords for each selected angle. 
For the location-aided scheme, the BS first uses the estimated user location to select $M$ candidate beams and then performs pilot-based beam training only within this reduced set. Therefore, its beam training complexity is $\mathcal O(M)$. For the vision-aided scheme, the neural network restricts the angular search to $T(\hat{\sigma}_\theta)$ codewords according to the estimated uncertainty $\hat{\sigma}_\theta$, where $T \ll J_\theta$. The complexity of different schemes is summarized in Table \ref{tab:complexity}.

\begin{table}[tbp]
	\centering
	\caption{Beam Training Complexity Comparison}
	\label{tab:complexity}
	\begin{tabular}{c|c}
		\hline
		\textbf{Beam Search Scheme} & \textbf{Asymptotic Complexity} \\ \hline
		Exhaustive Search & $\mathcal{O}(J_\alpha J_\theta )$ \\
		Hierarchical Search & $\mathcal{O}(K J_\alpha + J_\theta)$ \\
		Location-Aided Search & $\mathcal{O}(M)$ \\
		Vision-Aided Search & $\mathcal{O}(J_\alpha T)$ \\ \hline
	\end{tabular}
\end{table}

\subsubsection{Effective data rate}
To evaluate the tradeoff between beam alignment gain and beam training overhead, we use the effective data rate as the main performance metric. In each communication frame, the available time-frequency resources are divided into beam training and data transmission. Let $m_{\rm total}$ denote the total number of symbols in one frame. Then we have
\begin{align}
	m_{\rm total} = m_{t} + m_{d},
\end{align}
where $m_{t}$ is the number of symbols used for beam training and $m_{d}$ is the number of symbols used for data transmission. We define $m_{\rm CSI}$ as the number of symbols required for one channel state information reference signal (CSI-RS) transmission. If a beam search scheme tests $N_b$ candidate beams, the corresponding training overhead is given by $m_{t} = N_b  m_{\rm CSI}$.

To obtain a more practical rate metric, we introduce a signal-to-noise ratio (SNR) gap $\Gamma \ge 1$ to model the loss between the ideal Shannon rate and the rate achievable with practical transceivers. The link rate is written as
\begin{equation}
	R_{\rm link} = \log_2 \left( 1 + \frac{\rho}{\Gamma} \right) \quad \text,
\end{equation}
where $\rho$ is the received SNR. A larger $\Gamma$ indicates a larger implementation loss.

Assume that beam training is performed once every $T_u$ frames. The average beam training overhead per frame is therefore $N_b m_{\rm CSI}/T_u$. Accordingly, the effective data rate is defined as
\begin{equation}
	R_e = \frac{\left( m_{\rm total} - N_b m_{\rm CSI}/T_u \right) \log_2(1 + \rho / \Gamma)}{m_{\rm total}}.
\end{equation}

\section{Simulation Results}
In this section, simulation results are provided to evaluate the performance of the proposed curved beam codebook and the associated beam search schemes. The carrier frequency is $f_c = 30$ GHz. The BS is equipped with a ULA consisting of $N = 200$ antenna elements, yielding an overall aperture of $L$ = 1 m. The effective aperture of each antenna element is set to $A_e=d$, where $d$ is the antenna spacing. The considered service area obeys a depth range of $[3, 20]$ m and lies entirely within the Fresnel near-field region. Unless otherwise specified, the BS transmit power is normalized, and the angular coverage of the codebook is set to $[-60^\circ, 60^\circ]$.

For the overhead calculation, we follow the 5G NR  numerology with $\mu=3$ at 30 GHz \cite{3gpp38211}, where one frame contains $m_{\rm total}=1120$ symbols. We set the CSI-RS overhead per beam to $m_{\rm CSI}=2$ symbols, the beam update period to $T_u=3$ frames, and the SNR gap to $\Gamma=2$.

\vspace{-0.3 cm}
\subsection{Features of Curved Beams}
A rotated curved beam can steer the curved main-lobe trajectory toward different spatial directions while maintaining its long-focusing propagation property over a finite range. Fig.~\ref{fig: radiation pattern} illustrates the radiation patterns of the rotated curved beams. Fig.~\ref{a} shows the basic structure of a curved beam with $\alpha =0.06$, $\beta = -0.12$, and $\theta = -5^\circ$. It can be observed that the beam energy is concentrated along a curved main lobe trajectory, while several side lobes appear on one side of the main lobe. These side lobes are not merely undesired leakage components. Instead, they continuously provide energy to the main lobe during propagation, which helps sustain the beam intensity along the curved trajectory. Due to the finite aperture of the antenna array, the side lobes support the main lobe only within a limited propagation range, beyond which the beam gradually broadens.

Fig.~\ref{b} compares the beams generated by the accurate phase profile in {\bf Theorem~\ref{theory: rbeam}} and the closed-form phase expression obtained under the paraxial approximation in {\bf Proposition \ref{Pro: phase cf}} with $\alpha =0.06$, $\beta = -0.12$, and $\theta = -10^\circ$. In both cases, the high-energy region follows the predefined curved trajectory well. This consistency confirms that the proposed phase design effectively controls the beam propagation path. It also validates that the closed-form phase expression in {\bf Proposition~\ref{Pro: phase cf}} is able to provide an accurate and practical approximation for curved beam generation within the considered propagation range.

Fig.~\ref{c} further shows the radiation patterns of rotated curved beams with different rotation angles with $\alpha =0.06$ and $\beta = 0$. The main lobe trajectories remain well aligned with the predefined paths for different values of $\theta$, which demonstrates that the rotation operation can effectively adjust the curved beam direction. Meanwhile, the figure also shows the non-diffracting transmission region of the rotated curved beams characterized in {\bf Proposition \ref{pro: non-difracting}}. For rotated curved beams, the effective non-diffracting region is not symmetric with respect to the $z$-axis, due to the joint variation of the curved trajectory and side lobe structure under rotation. This makes the spatial coverage of curved-beam codebooks differ from that of conventional DFT or near-field polar-domain codebooks, and may affect beam prediction and tracking in mobile scenarios.

\begin{figure}[t]
	\centering
	\includegraphics[width= 2.8 in]{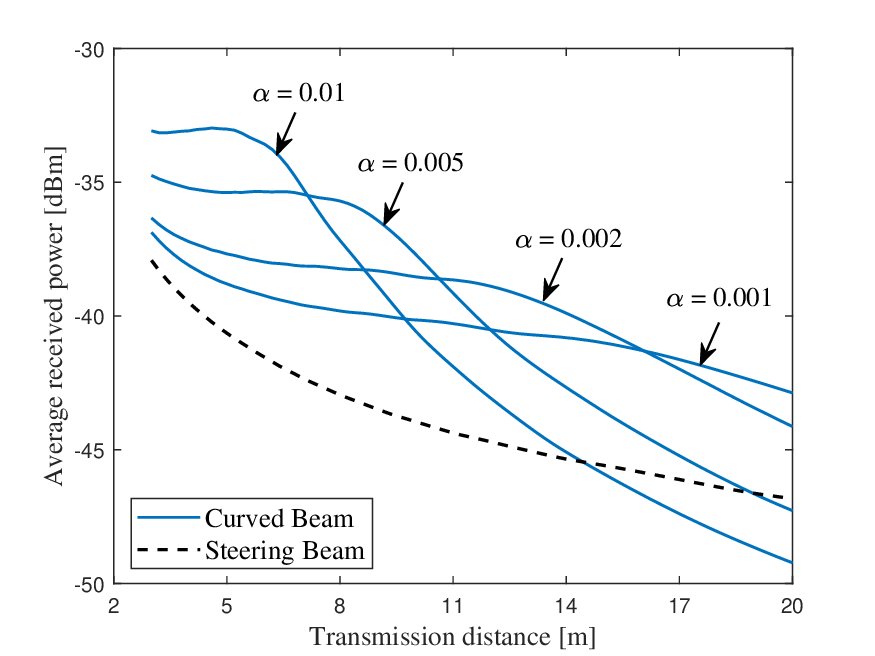}
	\caption{Average received power of curved beams with different curvature coefficients with $\beta = 0$. }\label{figure: multicurved}
	\vspace{-0.2 cm}
\end{figure}

\begin{figure}[t]
	\centering
	\includegraphics[width= 2.8 in]{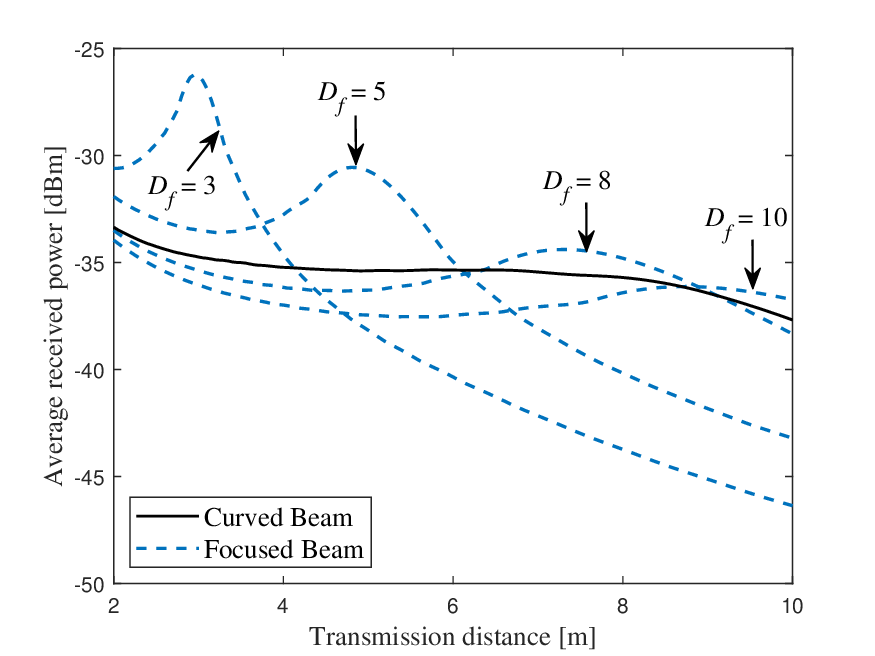}
	\caption{Average received power comparison between the curved beam and focused beams with different focal depths. }\label{figure: multifocused}
	\vspace{-0.2 cm}
\end{figure}

Fig.~\ref{figure: multicurved} evaluates the average received power of rotated curved beams with different curvature coefficients over the sectoral coverage region, with the conventional steering beam included as a benchmark. The curved beams achieve higher received power over most transmission distances, confirming their enhanced coverage capability along curved trajectories. For each curvature coefficient, the received power remains relatively stable within a certain distance range. However, due to the finite aperture of the antenna array, this stable coverage cannot be maintained indefinitely. Once the beam propagates beyond its effective non-diffracting range, diffraction broadening leads to a rapid power decrease. Moreover, the curvature coefficient $\alpha$ controls the tradeoff between the power level and the coverage depth. A larger $\alpha$ provides higher received power over a shorter range, whereas a smaller $\alpha$ extends the effective coverage distance at the cost of a lower average power level. As $\alpha$ decreases, the curved trajectory gradually approaches a straight path, and the received-power trend becomes closer to that of the steering beam.

Fig.~\ref{figure: multifocused} compares the average received power of the curved beam with $\alpha=0.005$ and focused beams with different focal depths $D_f$. The focused beams achieve higher received power around their respective focal depths, but the power decreases rapidly once the transmission distance deviates from the focal point. As a result, even a set of focused beams with different steering angles but the same focal depth provides strong coverage only over a narrow depth region. In contrast, the curved beam maintains a relatively stable received power over the considered distance range, demonstrating its advantage in continuous near-field coverage. This result indicates that focused beam codebooks require multiple beams with different focal depths to achieve stable depth-domain coverage, whereas curved beams can cover an extended propagation range with fewer codewords.

\vspace{-0.3 cm}
\subsection{Performance of Curved Beam Codebook}
Following the curved beam codebook construction strategy detailed in Section III, the dynamic angular sampling procedure yields $J_\theta = 173$ rotation angles for the predefined spatial range $[-60^\circ, 60^\circ]$. For a fair comparison, all evaluated codebooks are configured with the same number of angular samples. In particular, we construct three categories of codebooks for performance evaluation:
\begin{itemize}
	\item \textbf{Proposed Curved Beam Codebook:} The curved-beam codebook consists of multiple clusters, each associated with a curvature coefficient $\alpha$ and containing $J_\theta = 173$ angular codewords. The curvature coefficient $\alpha$ is defined over the range $[0.001,0.02]$, from which the initial curvature coefficient set $\mathcal{A}_0$ is generated. To evaluate the tradeoff between beam training overhead and beamforming performance, different downsampling factors are applied to $\mathcal{A}_0$, and two codebook configurations are constructed. Specifically, $\{K_d = 4, \delta = 1\} $ and $\{K_d = 8, \delta = 3\}$ are used to obtain $J_\alpha = 4$ and $J_\alpha = 2$, respectively.
	\item \textbf{Focused Beam Codebook:} Focused beams have been extensively studied for near-field communications. As a benchmark, we adopt the polar-domain codebook based on focused beams, constructed following the methodology detailed in \cite{focusedcodebook}. For a fair comparison, the focused-beam codebook is configured to have the same codebook size as the proposed curved-beam codebook.
	\item \textbf{Steering Beam Codebook:} As a benchmark, we consider the conventional far-field steering-beam codebook, which can be viewed as a special case of the focused-beam codebook with an infinite focal distance. Under the plane-wave assumption, each codeword is parameterized only by the steering angle. The codebook is one-dimensional and contains $J_\theta$ directional codewords, with the steering angles uniformly sampled over the angular domain.
\end{itemize}

\begin{figure}[t]
	\centering
	\includegraphics[width= 2.8 in]{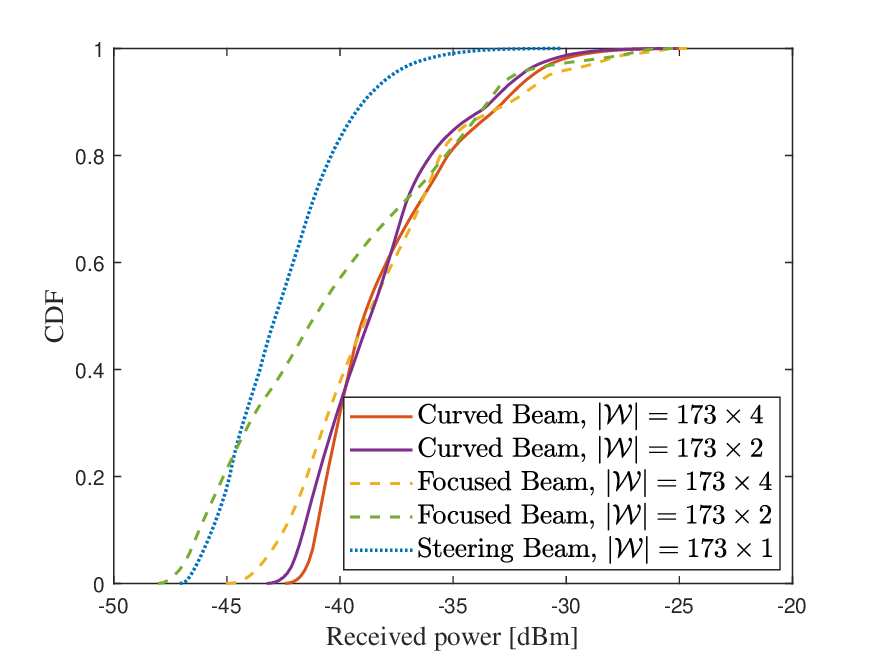}
	\caption{CDF of the maximum received power in the target region. }\label{figure: CDF}
	\vspace{-0.1 cm}
\end{figure}

Fig.~\ref{figure: CDF} shows the cumulative distribution function (CDF) of the maximum received power over the target coverage area for the five considered codebooks. The conventional steering beam codebook provides the lowest received power, since it fails to exploit depth-domain focusing in the near field. Compared with the benchmark codebooks, the proposed curved beam codebooks shift the CDF curves to the right, indicating higher received power for most user locations. In particular, the smaller curved-beam codebook with $|{\cal W}|=173\times2$ even achieves higher received power than the larger focused beam codebook with $|{\cal W}|=173\times4$ for some user locations. The curved beam and focused beam codebooks show comparable performance in the high-power region, while the focused beam codebooks have noticeable left tails in the low power region, indicating coverage gaps between discrete focal depths. These results show that, under the same codebook size, the curved-beam codebook reduces the low power tail observed in focused beam codebooks and provides more stable near-field coverage by distributing energy along continuous trajectories.

\begin{figure}[t]
	\centering
	\includegraphics[width= 2.8 in]{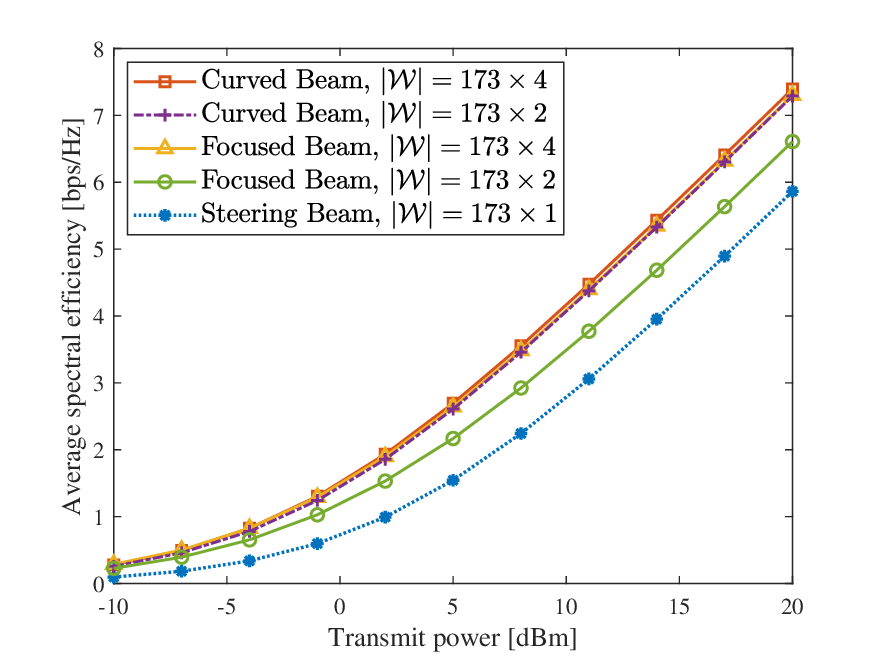}
	\caption{Average spectral efficiency versus the transmit power. }\label{figure: SE}
	\vspace{-0.2 cm}
\end{figure}

Fig.~\ref{figure: SE} compares the average spectral efficiency of different codebooks versus the transmit power. 
For the small codebook configuration, the proposed curved beam codebook clearly outperforms the focused beam codebook, showing its advantage under limited codebook sizes. When the codebook size increases, the performance gap between curved beams and focused beams becomes negligible. However, the two curved beam codebooks achieve almost the same spectral efficiency, while the focused beam codebook benefits significantly from the increased number of focal depths. This indicates that focused beams are more sensitive to radial sampling, whereas curved beams maintain stable average performance with fewer codewords due to their continuous trajectory-based coverage.

\vspace{-0.3 cm}
\subsection{Comparison of Beam Search Schemes}
\begin{figure}[t]
	\centering
	\includegraphics[width= 2.8 in]{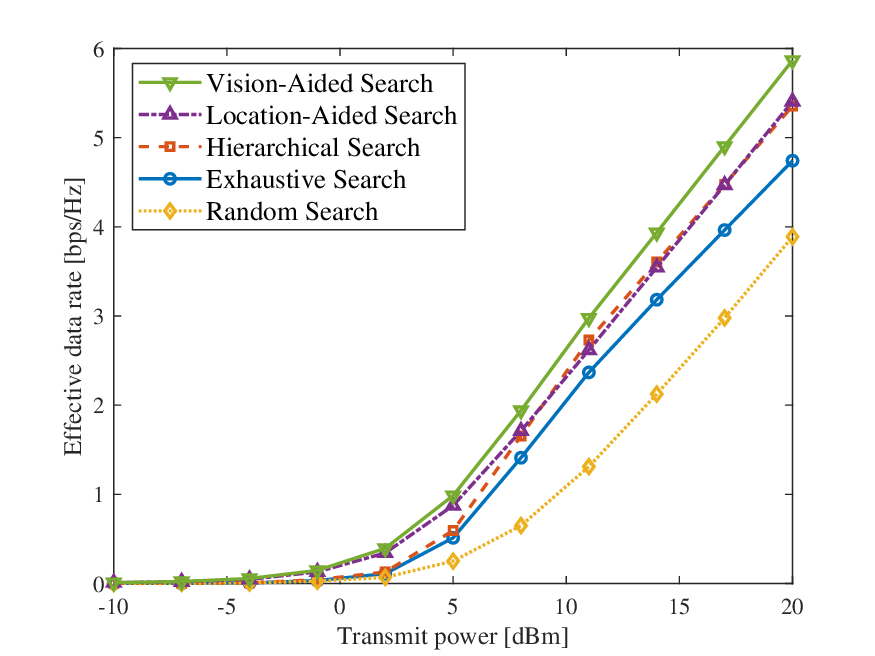}
	\caption{Effective data rate versus the transmit power for the curved beam codebook with $|\mathcal{W}| = 173\times 2$. }\label{figure: Rate}
	\vspace{-0.5 cm}
\end{figure}
We compare the effective data rate achieved by the beam search schemes described in Section~IV. Exhaustive search and random search are included as benchmarks. For the random search scheme, $20\%$ of the codewords are randomly selected from the full codebook without replacement. To ensure a fair comparison, all schemes are evaluated using the same set of UE positions. For this purpose, we use the DeepSense 6G dataset, Scenario 8 \cite{DeepSense}, which provides RGB images collected in a real-world vehicle-to-infrastructure scenario. We select the samples whose UE lateral displacement $x$ lies within $[-10,10]$ m. This filtering step removes only a small number of samples, and the resulting dataset contains 4000 samples.

For the considered search schemes, the main parameters are set as follows. In the hierarchical search scheme, the number of retained angular candidates is set to $K=1$. In the location-aided scheme, $M=30$ candidate beams are selected, and the estimated user location is corrupted by a uniformly distributed random error within $[-1,1]$ m for  each coordinate. In the vision-aided beam search scheme, the confidence coefficient is set to $b=1$, and the RGB images from the same dataset are used to determine the candidate angular region.

Fig.~\ref{figure: Rate} illustrates the effective data rate versus the transmit power when the curved beam codebook with $\mathcal|W| = 173 \times  2$ is employed. The vision-aided search scheme achieves the highest effective data rate over the considered transmit power range, since it effectively narrows the candidate beam space using visual information and thus reduces the beam training overhead while maintaining reliable beam alignment. The hierarchical and location-aided search schemes also outperform exhaustive search, showing that reducing over-the-air beam measurements can improve the effective data rate even if exhaustive search provides the maximum received power during beam selection. In contrast, random search gives the lowest effective data rate. Although it reduces the signaling overhead, the randomly selected codewords may not contain the optimal or near-optimal beam, resulting in a considerable beamforming gain loss. These results demonstrate that auxiliary information is beneficial for reducing the beam training overhead of near-field codebooks while maintaining reliable beam alignment.

\section{Conclusion}
In this paper, we proposed a curved beam based codebook for near-field communications. By employing the caustic principle, a parameterized framework was developed to characterize rotated curved beams with parabolic trajectories. The required phase profile was derived to form the curved beam vector, and a closed-form expression was further obtained in the paraxial regime. Then, by analyzing the correlation characteristics of curved beam vectors, the codebook was constructed through sampling the trajectory shape and rotation parameters. Since the steering beam can be regarded as a special case of the curved beam, the proposed framework also provides a flexible way to construct codebooks that cover hybrid far-field and near-field regions by appropriately selecting the curvature coefficients. Based on the constructed codebook, the codeword selection problem was formulated, and hierarchical, location-aided, and vision-aided beam search schemes were further developed to reduce beam-training overhead. Numerical results showed that the proposed curved beam codebook provides more stable near-field coverage than conventional codebooks under limited codebook sizes. The results also demonstrated that location and environmental sensing information play an important role in reducing near-field beam training overhead and improving the effective data rate. These findings show that curved beams are a promising candidate for near-field codebook design, especially when the codebook size and training overhead are constrained.

In future work, the proposed curved beam codebook can be further extended to near-field mobility management and beam tracking. In this case, the asymmetric spatial coverage of rotated curved beams should be carefully considered. Moreover, in complex blockage scenarios, the codebook parameters need to be further optimized based on the obstacle distribution and the target coverage region.

\section*{Appendix~A: Proof of Theorem \ref{theory: rbeam}}
\label{Appendix:A}
\renewcommand{\theequation}{A.\arabic{equation}}
\setcounter{equation}{0}

Consider the curved beam $x=f(z)=\alpha z^2 +\beta z$ generated by a parent beam vector in the $z$-$x$ Cartesian plane. We randomly select a reference point $Q$ on this curved trajectory, and denote the location of $Q$ as $(x_0, z_0)$. Since the curved beam is formed as the envelope of a family of tangents, we focus on the tangent line at $Q$ which is denoted by $x=g(z)$. The equation for $x=g(z)$ can be expressed as
\begin{align}\label{eq: tangent line}
	g(z) - x_0 = (z - z_0)\tan\theta_0,
\end{align}
where $\theta_0$ is the tangent angle. 

Based on \eqref{eq: tangent line}, the tangent line $g(z)$ intersects the $x$-axis at the position $\xi_0 = -\alpha z_0^2 $. We denote the transmitted phase at x-axis coordinate $\xi$ as $\Phi(\xi)$. According to the principles of wave propagation, the steering angles of the emitted rays are determined by the spatial phase gradient along the aperture. Thus, the derivative of the phase $\Phi(\xi)$ at $\xi_0$ is given by
\begin{align}
	\frac{d \Phi (\xi_0)}{d\xi_0}= k_0 \sin \theta_0.
\end{align}

\begin{figure}[t!]
	\centering
	\includegraphics[width= 2.4 in]{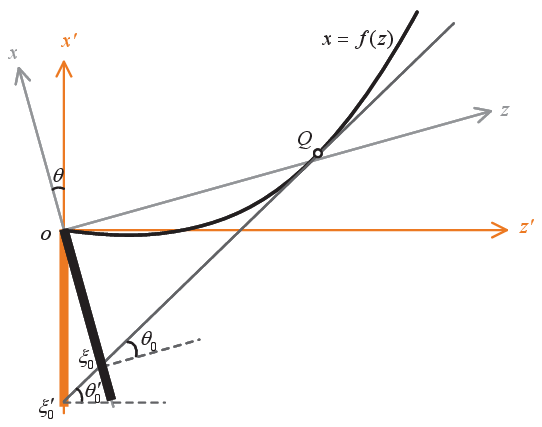}
	\caption{Diagram of the rotated curved beam. }\label{figure: 1}
	\vspace{-0.4 cm}
\end{figure}

As illustrated in Fig. \ref{figure: 1}, consider a counterclockwise rotation of the curved beam $x=f(z)$ around the origin $o$ by an angle $\theta$. Let $z'ox'$ denote the rotated coordinate system. Following this rotation, the coordinates of point $Q$ are transformed to $(z_0', x_0')$ according to the rotation matrix
\begin{align}\label{eq: rotation equation}
	\begin{bmatrix}
		z_0' \\
		x_0'
	\end{bmatrix}
	= \begin{pmatrix}
		\cos \theta & -\sin \theta \\
		\sin \theta & \cos \theta
	\end{pmatrix}
	\begin{bmatrix}
		z_0 \\
		x_0
	\end{bmatrix}.
\end{align} 

In $x'oz'$, we can straightforwardly obtain that the tangent angle of the curved beam at $Q$ is shifted to $\theta_0'= \theta_0 + \theta$. Let $\xi_0'$ denote the intersection point on the $x'$-axis, the spatial phase gradient of $\Phi(\xi')$ evaluated at $\xi_0'$ is expressed as
\begin{align}\label{eq: A.6}
	\frac{d \Phi (\xi_0')}{d\xi_0'}= k_0 \sin (\theta_0 + \theta).
\end{align}

Furthermore, from the geometric relationship in Fig. \ref{figure: 1}, we have $\xi_0'= x_0' - z_0' \tan (\theta_0 + \theta)$. By applying the tangent addition formula to the term $\tan (\theta_0 + \theta)$, we obtain
\begin{align}\label{eq: trans distance}
	\xi_0'(1- \tan\theta_0  \tan\theta)&= x_0'(1- \tan\theta_0  \tan\theta) \nonumber \\
	& - z_0'(\tan\theta_0 + \tan\theta) .
\end{align}

Let $y(z_0,\theta)$ represent the right-hand side of the equation \eqref{eq: trans distance}, i.e., $y(z_0,\theta)= x_0'(1- \tan\theta_0  \tan\theta) - z_0'(\tan\theta_0 + \tan\theta) $. By substituting the rotation transformation \eqref{eq: rotation equation} into this expression, $y(z_0,\theta)$ is derived as follows
\begin{align}\label{eq: y}
	y(z_0,\theta) &=  \frac{x_0 - z_0 \tan \theta_0}{\cos \theta} =  \frac{\xi_0}{\cos \theta}.
\end{align}

Recalling that $\xi_0 = -\alpha z_0^2$, the tangent angle can be expressed as $\tan \theta_0 = 2\sqrt{- \alpha \xi_0} + \beta$. On this basis, we substitute \eqref{eq: y} into \eqref{eq: trans distance}, the relationship between $\xi_0'$ and $\tan \theta_0$ is given by
\begin{align}\label{eq: tan and xi}
	\xi'_0 = \frac{(\tan\theta_0 -\beta)^2/4\alpha}{ \tan\theta_0 \sin\theta - \cos\theta}.
\end{align}

Using \eqref{eq: tan and xi}, we obtain the possible solutions of $\tan\theta_0$ as follows
\begin{align}
	\tan\theta_0 &=   \pm 2 \sqrt{\alpha^2 \xi_0'^2\sin^2 \theta + \alpha \xi_0' (\beta\sin \theta - \cos\theta)} \nonumber \\
	&+\beta + 2\alpha \xi_0' \sin\theta.
\end{align}

Consider the special case when $\theta \to 0$, we have $\tan\theta_0 \to \beta + 2\sqrt{-\alpha \xi_0'} $. Therefore, $\tan\theta_0$ is given by
\begin{align}\label{eq: A.9}
	\tan\theta_0 &= 2 \sqrt{\alpha^2 \xi_0'^2\sin^2 \theta + \alpha \xi_0' (\beta\sin \theta - \cos\theta) } \nonumber \\
	&+\beta + 2\alpha \xi_0' \sin\theta.
\end{align}

By substituting \eqref{eq: A.9} into \eqref{eq: A.6}, the analytical expression of $\Phi(\xi')$ is obtained, which represents the phase distribution for the rotated curved beam with parameters ${\bf \Upsilon} = \left\{\alpha, \beta, \theta \right\}$. Then the proof is complete.

\section*{Appendix~B: Proof of Proposition \ref{Pro: phase cf}}
\label{Appendix:B}
\renewcommand{\theequation}{B.\arabic{equation}}
\setcounter{equation}{0}

Under the paraxial assumption, for arbitrary reference point $Q$ on the parent beam, the tangent angle $\theta_0$ at $Q$ is quite small, so $\sin \theta_0 \approx \tan \theta_0$ and $\cos \theta_0 \approx 1$ hold. Then the derivative of the phase $\Phi(\xi)$ for the curved beam with rotated angle $\theta$ is expressed as
\begin{align}\label{eq: deriv phase}
	\frac{d \Phi (\xi;{\bf \Upsilon})}{d\xi} &= k_0 \sin(\theta_0 + \theta ) \nonumber \\
	&\approx k_0 \tan\theta_0\cos\theta + k_0 \sin\theta.
\end{align}
where $\tan \theta_0 = \eta(\xi,\theta)$ is provided in \eqref{eq: tangent theta}.

When $\theta = 0$, the phase distribution can be readily obtained as $\Phi(\xi;{\bf \Upsilon}) = - \frac{4}{3}k_0\sqrt{-\alpha \xi^3} + C_0$, where $C_0$ is an arbitrary constant. We denote $A = \alpha \sin\theta$ and $B = \alpha(\beta\sin \theta - \cos\theta)$. By substituting \eqref{eq: tangent theta} into \eqref{eq: deriv phase}, the phase $\Phi (\xi;{\bf \Upsilon})$ for $ \theta \neq 0$ is derived as
\begin{align}\label{eq: B.2}
	\Phi (\xi;{\bf \Upsilon}) &=  \int_0 ^{\xi} \left( k_0 \tan\theta_0\cos\theta + k_0 \sin\theta \right) d x \nonumber \\
	&= k_0 \left( \beta \cos\theta + \sin\theta \right) \xi + k_0A \xi^2 \cos\theta \nonumber \\
	& + 2 k_0  \cos\theta\int_0^{\xi}\sqrt{A^2x^2+ B x}  d x.
\end{align}

The integral term $I_0 = \int_0^\xi \sqrt{A^2x^2 + Bx} dx$ in \eqref{eq: B.2} can be further simplified as follows
\begin{align}\label{eq: B.3}
	I_0 &= \int_0^\xi \sqrt{A^2\left(x+ \frac{B}{2A^2}\right)^2 - \frac{B^2}{4A^2}} dx \nonumber \\
	&\overset{(a)}{=} \int_{B/2A^2}^{\xi+B/2A^2} \sqrt{A^2 u^2 - \frac{B^2}{4A^2}} du \nonumber \\
	&\overset{(b)}{=} - \frac{B^2}{8 |A|^3} \ln \left|\left|A\right|\left( \xi + \frac{B}{2A^2} \right)  + \sqrt{A^2\xi^2+ B \xi}   \right| \nonumber \\
	&+\frac{1}{2} \left(\xi+ \frac{B}{2A^2}\right)\sqrt{A^2\xi^2 + B\xi}+c,
\end{align}
where $c= \frac{B^2}{8 |A|^3} \ln  \frac{B}{2|A|}$ is independent of $\xi$. $(a)$ is from the change of variable $u = x + \frac{B}{2A^2}$. $(b)$ is obtained by using \cite[eq. (2.271.3)]{Intetable}. By substituting \eqref{eq: B.3} into \eqref{eq: B.2}, the closed-form phase distribution is obtained. Then the proof is complete.

\vspace{-0.2 cm}
\bibliographystyle{IEEEtran}
\bibliography{reference}


\end{document}